# DYNAMIC MODEL-BASED VERIFICATION OF HARDWARE ARCHITECTURE SELECTION FOR A DISTRIBUTED INDUSTRIAL PROCESS CONTROL SYSTEM IN A CHEMICAL PLANT

***G. Degtyarev[1], R. Zakirzyanov[2]***

[1] Kazan National Research Technical University named after A.N. Tupolev - KAI
10, Karl Marx st., Kazan, Russia, 420111

[2] NEXT Engineering LLC
62, Sibgat Khakim st., Kazan, Russia, 421001

*E-mail:* gldegtyarev@kai.ru, zr@nexteng.ru

*Abstract. This paper addresses the problem of hardware architecture verification for distributed industrial automated process control systems (APCS) deployed at large-scale chemical plants under conditions of incomplete information about the controlled process. The hardware architecture of an APCS is typically designed at the early stages of system development based primarily on the engineer’s experience. As a result, the obtained architecture is rarely evaluated in terms of its impact on the control performance of the dynamic process. A method for the verification and comparison of alternative hardware architectures of industrial control systems using a dynamic model of the technological process is proposed. The hardware architecture is represented as a set of communication channels between the controlled process and the controller. As a case study, a mathematical model of the absorption unit of a sulfuric acid production plant was developed, its parameters were identified from historical process data, and a controller was synthesized using the linear matrix inequality (LMI) approach. Closed-loop simulations were performed for two alternative APCS hardware architectures: one synthesized using specialized optimization software and another designed manually by an engineer. A set of metrics for their comparative evaluation is proposed. The results demonstrate that the synthesized architecture, owing to the use of high-performance controllers, provides lower signal transmission delays while achieving comparable or superior control quality indicators.*

## Introduction

Modern industrial enterprises are characterized by a high level of automation. Automated process control systems (APCS) are used to maintain product quality, protect people and the environment, and reduce production costs. Automation is particularly extensive in industries with continuous processes, such as the chemical, petrochemical, and oil and gas industries. In these industries, a shutdown or a deviation from normal operating conditions can cause substantial economic losses and risks to personnel and the environment. Modern APCS are generally implemented using integrated hardware platforms. Examples include distributed control systems (DCS) and systems based on programmable logic controllers (PLCs) and supervisory control and data acquisition (SCADA).

Open APCS technologies, such as OPAS and Open APCS [1], have been developed in recent years. They enable equipment from different manufacturers to be integrated into a single system, providing interoperability and cross-platform compatibility. These developments increase both the importance of selecting a cost-effective APCS hardware architecture and the complexity of its design. In this paper, APCS hardware architecture is defined as the arrangement of hardware devices (controllers, servers, input/output modules, and network equipment) interconnected by communication channels. APCS hardware generally has a hierarchical architecture with several levels. The number of physical levels and the equipment at each level depend on the scale and geographical distribution of the plant, as well as reliability and performance requirements.

The hardware architecture of such systems is designed at an early stage of a project, when information about the plant, operating algorithms, and process dynamics is incomplete. In practice, only preliminary information on the number of input/output points (IOs), the geographical distribution of equipment, and general system reliability and performance requirements is available. Nevertheless, a hardware architecture that satisfies performance and reliability constraints at minimum cost must be determined at this stage. Errors in APCS architecture selection can result in substantial costs for subsequent changes to design documentation, additional equipment purchases, and software modifications.

Architecture synthesis for technical systems has received considerable attention in recent years [2, 3]. The selection and construction of APCS hardware architectures are examined in detail in [4–6]. The task is formulated as a combinatorial optimization problem with multiple constraints and solved using the ant colony optimization metaheuristic. A detailed description of metaheuristic optimization algorithms is provided in [7].

However, existing hardware architecture synthesis methods generally do not account for the effect of the selected architecture on plant control performance. Data transmission delays, delay variations, sampling intervals, and packet losses can significantly affect stability and control performance, especially in fast processes. The effect of network infrastructure may be small for chemical processes with substantial inertia. However, when fast control loops are present, an unsuitable architecture can increase settling time and overshoot, and can even destabilize the system. Therefore, APCS hardware architecture must be verified with the dynamics of the actual plant taken into account.

The aim of this study is to develop a method for verifying and comparing alternative hierarchical APCS hardware architectures using a process model. The selected architecture is represented by communication channels between the plant and the controller. This allows different APCS architectures to be compared at an early design stage, before implementation at the plant.

## Literature review

Architecture synthesis for technical systems is an active area of research. The optimization of robotic assembly system architectures is considered in [2]. General principles for the development and application of digital twins are provided in [8]. The construction of distributed control system architectures is addressed in [9, 10]. The synthesis of complex system architectures is discussed in the monograph [11], while methods and algorithms for optimizing hierarchical architectures are examined in detail in [12]. However, most studies consider the system architecture separately from the dynamics of the controlled process.

A wide range of optimization methods has been developed. These methods can be divided into exact and approximate methods. Exact methods generally require substantial computational resources, which limits their application to large-scale problems. Approximate methods do not guarantee an exact solution, but can provide a sufficiently near-optimal solution at a moderate computational cost. Metaheuristic algorithms inspired by biological behavior or natural phenomena are widely used for combinatorial optimization [7]. Common examples include genetic algorithms [13], particle swarm optimization [14], the grey wolf optimizer [15], and ant colony optimization (ACO) [16].

The APCS hardware architecture synthesis methods proposed in [4, 5, 10] combine deterministic construction of a hierarchical tree with metaheuristic selection of device types. This ensures that the main structural constraints are satisfied during solution construction and substantially reduces the number of infeasible configurations. In addition, an adaptive heuristic and methods for tuning algorithm hyperparameters are proposed in [4, 5]. These improve the probability of constructing feasible solutions near the boundary of the feasible region.

However, architecture synthesis determines only static system characteristics: cost, reliability, and the allowable signal processing time. The effect of the selected architecture on system dynamics remains outside the problem formulation. In an actual APCS, the control loop is closed through a sequence of hardware devices and communication channels that introduce transmission delays and information losses. Such systems form a distinct class known as networked control systems [17]. Stability analysis and controller synthesis for these systems require network effects to be considered, since even moderate delays can significantly impair control performance or destabilize the system.

Linear matrix inequalities (LMIs) are effectively used for multivariable controller synthesis with network effects [18, 19]. They allow plant dimensionality, network delays, model uncertainties, unmeasured disturbances, and control constraints to be taken into account. An advantage of this approach is that controller synthesis is reduced to a convex optimization problem for which efficient numerical methods are available. The LMI approach provides guaranteed robust stability of the closed-loop system in the presence of external disturbances and parametric uncertainties.

Another area of research concerns mathematical models of industrial processes. Detailed models that reproduce the dynamics of an actual plant are referred to as digital twins [8]. A simplified dynamic plant model is proposed for APCS architecture verification at an early design stage. This model can subsequently be developed into a digital twin. If a digital twin model of the plant is already available, it can also be used to analyze the control system architecture. Modeling of chemical process systems is discussed in [20, 21]. Both grey-box methods, which retain the physical meaning of model parameters, and black-box methods are used for parameter identification.

Despite extensive research in each of these areas, their combined application remains insufficiently studied. This defines the focus of the present work.

## Formulation of the hardware architecture synthesis problem

The APCS hardware architecture is represented as a tree (a connected acyclic graph) whose vertices correspond to devices and whose edges represent communication channels:

$$\mathcal{G} = (\mathcal{V}, \mathcal{E}), \tag{1}$$

where $V$ is the set of system devices and $E$ is the set of communication channels. Each device type in the set of types $U$ is described by a parameter vector:

$$u_i = (\mathcal{C}_i, \mathcal{N}_i, \mathcal{R}_i, \mathcal{P}_i, \mathcal{T}_i, \delta_i, \mathcal{M}_i, \sigma_i)^T, \quad i = \overline{1, \mathcal{U}}, \tag{2}$$

where $\mathcal{C}_i$ is the device cost, $\mathcal{N}_i$ is the number of connectable channels, $\mathcal{R}_i$ is the memory capacity, $\mathcal{P}_i$ is the failure probability, $\mathcal{T}_i$ characterizes performance as the execution time of one instruction, $\delta_i$ is the operating role (processor or relay), $\mathcal{M}_i$ is the maximum number of child devices, and $\sigma_i$ is the transmission delay of a relay. These parameters are specified by the manufacturer and are assumed to be known.

Each device performs one of two roles: processor or relay. A processor is a device capable of processing information, such as a control PLC or a server. A relay is a device that can only transfer information, such as a network switch or an input/output module. A set of control loops is also specified. Each loop is characterized by its number of physical IOs, required memory, and number of processing instructions. Processors cyclically execute the programs of all control loops assigned to them. Only devices at the lowest hierarchical level (tree leaves) are directly connected to field equipment and can receive measurements from the plant and issue control inputs.

Several structural constraints are imposed. The tree has a single root, leaves have no child devices, and each node has at most $\mathcal{M}_i$ child devices. Each control loop is connected to exactly one leaf and assigned to exactly one processor. A processor can execute only those loops connected to leaves in its subtree. A memory constraint is also imposed on each processor: the total memory required by its assigned loops must not exceed the device memory capacity. In addition, the total number of IOs of all loops connected to a leaf must not exceed the number of input/output channels of that leaf.

The objective is to minimize the total hardware cost:

$$\mathcal{C}^* = \min_{\mathcal{G}} \sum_{v \in \mathcal{V}} \mathcal{C}_v, \tag{3}$$

where $\mathcal{C}^*$ is the optimal objective value and $\mathcal{C}_v$ is the cost of device $v$. Structural constraints ensuring physical realizability must be satisfied, together with reliability and performance constraints. The reliability constraint is expressed as:

$$\mathcal{P}_{sys} = 1 - \prod_{v \in \mathcal{V}} (1 - \mathcal{P}_v) \leq \mathcal{P}_{max}, \tag{4}$$

where $\mathcal{P}_{sys}$ is the system failure probability, $\mathcal{P}_v$ is the failure probability of device $v$, and $\mathcal{P}_{max}$ is the maximum allowable failure probability. The system is assumed to fail if any of its components fails, and component failures are assumed to be independent. The device failure probability over a specified operating interval $\mathcal{T}_{\mathrm{op}}$ is determined from the failure rate $\lambda_v$: $\mathcal{P}_v = 1 - \exp(-\lambda_v \mathcal{T}_{\mathrm{op}})$.

In addition, the processing time $\mathcal{T}_a$ of control loop $a$ must not exceed the specified limit $\mathcal{T}_{max}$:

$$\mathcal{T}_a \leq \mathcal{T}_{max}. \tag{5}$$

The processing time of a control loop comprises the time required to execute the instructions of the loops assigned to its processor and the total delay introduced by relays on the path from the leaf to the processor and back.

The task is solved using a hybrid algorithm that combines deterministic construction of a hierarchical tree with probabilistic selection of device types. The algorithm is described in detail in [4, 5, 10].

Two hardware architectures are considered (Fig. 1): a manually designed architecture (a) and an architecture synthesized by the proposed cost-minimization algorithm (b). Both architectures are feasible and satisfy the reliability and signal processing time constraints, but differ in cost and other static characteristics (Table 1). The cost of architecture (b) is 32% lower than that of the manually designed architecture (a). However, the effect of architecture on the control performance of the dynamic process remained unresolved. This motivated the development of an architecture verification procedure based on a dynamic model.

Architecture (a) consists of three branches of the same type with identical input/output modules. One REGUL R500 control PLC (RegLab LLC, Yekaterinburg) is installed in each equipment room. Architecture (b) uses more processors and a more diverse set of input/output modules. The cost reduction is achieved by introducing an additional level of concentrators into the signal path. However, the total signal processing time is governed primarily by the PLC application cycle. This cycle is substantially shorter for the MKLogic-500 PLCs used in architecture (b) than for the REGUL R500 PLCs used in architecture (a). Consequently, as shown below, the synthesized architecture (b) has a lower total delay.

*Table 1*

**Comparison of the manually designed architecture (a) and the algorithmically synthesized architecture (b)**

| Parameter | Architecture (a) | Architecture (b) |
| --- | --- | --- |
| Cost, conventional units | 6470 | 4386 |
| Maximum signal processing time, s | 0.755 | 0.355 |
| Failure probability P | 0.110 | 0.172 |
| Number of devices | 68 | 106 |
| Number of processors | 3 | 6 |
| Number of relays | 65 | 100 |

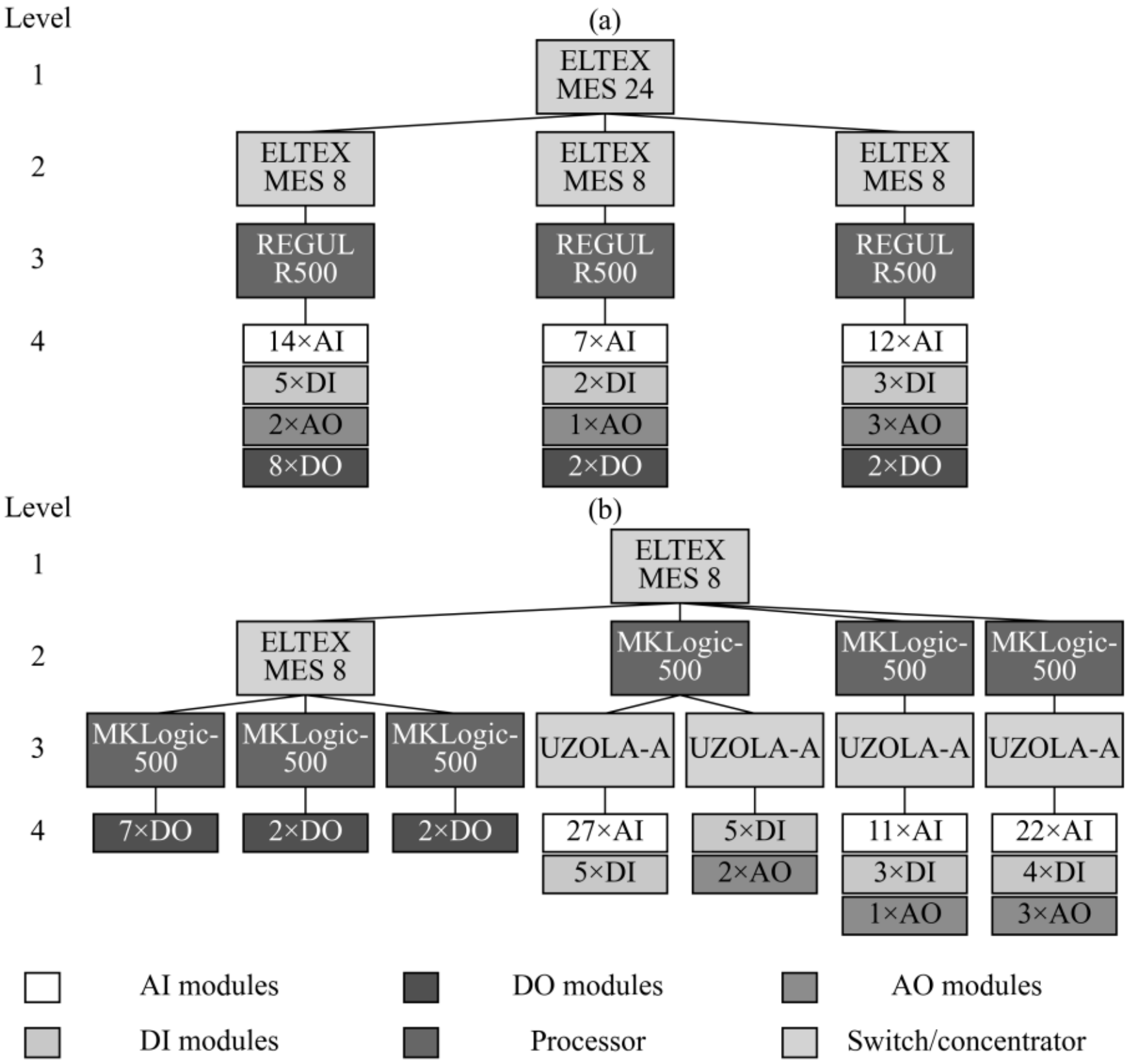

Fig. 1. Two hardware architectures of the sulfuric acid production APCS: (a) manually designed architecture; (b) architecture synthesized by the optimization algorithm

## Plant under study

APCS architecture verification is examined using a sulfuric acid production unit at a chemical plant. This unit was selected because of its operational importance and the presence of control loops with different dynamics. Sulfuric acid is produced by the contact process [22], which comprises three consecutive exothermic stages: sulfur combustion to form $SO_2$, catalytic oxidation of $SO_2$ to $SO_3$, and absorption of $SO_3$ in sulfuric acid. The substantial heat release at each stage imposes stringent requirements on temperature control accuracy.

The task was addressed during the replacement of an imported APCS that had reached the end of its designated service life with a trusted hardware and software platform, in accordance with Russian Government Resolution No. 1912 of November 14, 2023 [23]. The system comprised 1063 monitoring and control variables. The absorption unit, specifically the monohydrate absorber 2MNG at the final production stage, was selected to study the effect of architecture on control performance. Acid concentration and temperature in the absorber feed, the acid tank level, and the absorber feed flow rate must be maintained in this unit. Detailed modeling of sulfuric acid production by the contact process is discussed in [21, 22].

The unit comprises an absorber, an acid tank, a circulation pump, heat exchangers, control valves, and temperature, level, flow, and concentration sensors. The main controlled variables are acid concentration and temperature in the absorber feed, the acid tank level, and the absorber feed flow rate. Control is implemented using a water supply valve, a cooler bypass valve for temperature control, an acid discharge valve, and a variable-frequency pump drive. A functional diagram of the unit is shown in Fig. 2.

Stable operation of the unit directly affects production efficiency. Deviations in temperature or acid concentration reduce absorption efficiency and product quality. The control loops have substantially different dynamics. The absorber feed flow control loop is fast, with a time constant of a few seconds determined by the dynamics of the variable-frequency pump drive. The concentration and level control loops are slow. Their time constants are governed by the hydraulic and thermal inertia of the acid tank and heat exchangers and are on the order of tens of minutes. These differences make the unit suitable for studying the effect of communication channels on system dynamics.

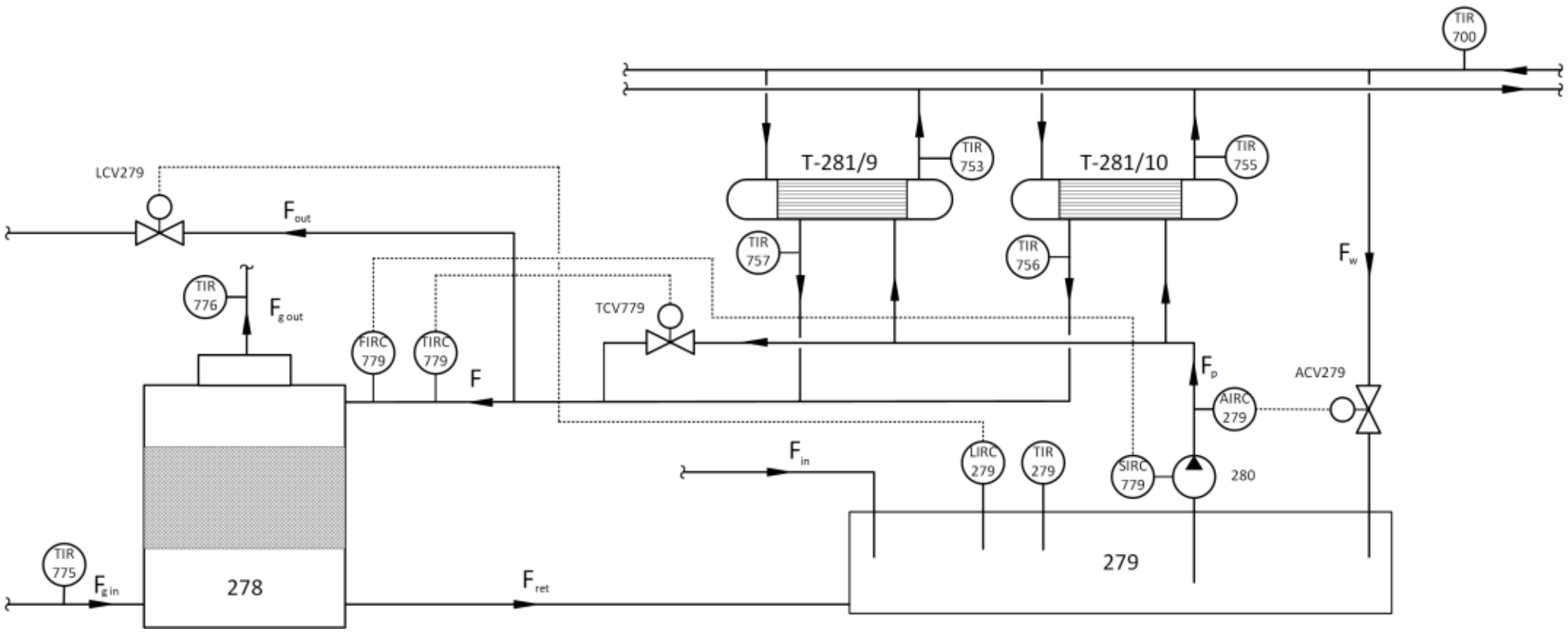

Fig. 2. Functional diagram of the industrial process

## Mathematical model of the absorption unit

A lumped-parameter dynamic model is used in this study. Spatial distributions of concentration and temperature within the equipment are not modeled, since reproducing the dynamics of the measured and controlled variables is sufficient for architecture verification. Concentration and temperature are treated as averaged process variables. Plant dynamics are described by differential equations, which are expressed in state-space form after linearization at the operating point.

Changes in acid concentration are determined by the mass balance [20]. Concentration is affected by the monohydrate inflow, water supply, acid flow rate, and liquid volume in the tank. The concentration equation is:

$$\frac{dC}{dt} = \frac{F_{in}(C_{in}-C)+F_{ret}(C_{ret}-C)+F_w(C_w-C)}{V(L)}, \tag{6}$$

where $C$ is the acid concentration, $F_{in}$ is the monohydrate inflow rate, $C_{in}$ is its concentration, $F_{ret}$ is the return flow rate from the absorber, $C_{ret}$ is its concentration, $F_w$ is the water flow rate, $C_w = 0$ is the acid concentration in water, and $V(L)$ is the liquid volume in the tank. During linearization, the volume is approximated by $V(L) = A_s \cdot L$ with a constant cross-sectional area $A_s$, thereby removing the denominator nonlinearity.

Temperature dynamics are determined by the heat balance:

$$\frac{dT}{dt} = \frac{T_{mix}-T}{\tau_T} + k_F(F - F_0) + k_w(T_w - T_{w0}), \tag{7}$$

where $T$ is the acid temperature, $T_{mix}$ is the mixing temperature, $\tau_T$ is the time constant, $F$ is the absorber feed flow rate, and $T_w$ is the cooling water temperature. The mixing temperature is determined by the position of the heat exchanger bypass valve and is expressed in terms of the mixing fraction $\alpha_T$:

$$T_{mix} = \alpha_T T_h + (1 - \alpha_T)T_c, \tag{8}$$

where $T_h$ and $T_c$ are the temperatures of the hot and cold streams, respectively.

The tank level is determined by the flow balance:

$$\frac{dL}{dt} = \frac{1}{A_s(L)}(F_w + F_{in} + F_{abs} - F_{out}), \tag{9}$$

where $L$ is the tank level, $F_{abs}$ is the flow rate of acid formed by absorption, $F_{out}$ is the acid discharge flow rate, and $A_s(L)$ is the liquid cross-sectional area in the tank.

The dynamics of control valves and pumps are described by first-order lag models:

$$\frac{du}{dt} = -\frac{1}{\tau_u}u + \frac{k_u}{\tau_u}u_{cmd}, \tag{10}$$

where $u$ is the current actuator position, $u_{cmd}$ is the control command, $\tau_u$ is the time constant, and $k_u$ is the gain.

The model was linearized at the operating point for controller synthesis and stability analysis. The linearized system is expressed in state-space form:

$$\begin{gathered} \dot{x} = Ax + Bu + G_m d_m + G_h d_h \\ y = C_y x \end{gathered}, \tag{11}$$

where $x$ is the state vector, $u$ is the control vector, $d_m$ is the measured disturbance vector, $d_h$ is the unmeasured disturbance vector, $A$ is the system matrix, $B$ is the input matrix, $G_m$ and $G_h$ are the disturbance matrices, and $C_y$ is the output matrix.

The state vector is:

$$x = (C, T, L, F, F_w, F_{out}, \alpha_T, C_{mix})^T, \tag{12}$$

where $C_{mix}$ is the acid concentration in the absorber feed after mixing with water. The variable $C_{mix}$ has its own mixing dynamics in the pipeline and is described by:

$$C_{mix} = \frac{1}{\tau_{mix}}(C_{mix,ss} - C_{mix}), \tag{13}$$

where $C_{mix,ss}$ is the steady-state value determined from the mass balance at the current values of $C$, $F_w$, and $F$. The time constant $\tau_{mix}$ was calculated from the pipeline geometry.

The control vector is:

$$u = (u_A, u_T, u_L, u_F)^T, \tag{14}$$

where $u_A$ is the command to the water supply valve, $u_T$ is the command to the temperature loop bypass valve, $u_L$ is the command to the acid discharge valve, and $u_F$ is the signal to the variable-frequency pump drive.

Measured disturbances include the cooling water temperature and the flow rate and concentration of the acid stream entering from the drying unit. Unmeasured disturbances include variations in heat and mass transfer coefficients and random changes in hydraulic characteristics.

Linearization was performed around an operating point defined by the median values of process variables over a stationary interval of the historical data:

$$x_0 = (C_0, T_0, L_0, F_0, F_{w0}, F_{out0}, \alpha_{T0}, C_{mix0})^T, \tag{15}$$

where the components of $x_0$ are the steady-state values of the state variables. The coefficients $k_F$ and $k_w$ in (7) are the partial derivatives of $T_{mix}$ with respect to $F$ and $T_w$ at the operating point. The linearized system was verified to be fully controllable and observable. This guarantees the existence of a control law that permits arbitrary closed-loop pole placement and enables unmeasured state variables to be reconstructed using an observer.

## Model parameter identification

Model parameters were calculated from equipment specifications and process operating specifications, and then refined by identification. Historical data from the SCADA system of an operating plant were used for identification. The data were preprocessed by alignment to a common time grid, filtering, and interpolation.

Parameters were identified by minimizing the mean squared error between the model outputs and the historical data:

$$J = \frac{1}{N} \sum_{k=1}^{N} (y_k - y_{model,k})^2, \tag{16}$$

where $J$ is the error functional, $y_k$ is a historical measurement, $y_{model,k}$ is the model output, and $N$ is the number of samples. N4SID subspace identification [24] and grey-box identification were performed in MATLAB. In grey-box identification, the model structure is specified from physical laws in the form of (11), and only its coefficients are identified. This preserves the physical meaning of the parameters. The highest identification accuracy was obtained for the flow, level, and temperature channels.

The model was also validated in free simulation, in which plant dynamics were reproduced without using historical output measurements. The analytical model without parameter identification was found to have insufficient accuracy, while the black-box model exhibited reduced stability outside the training sample. The proposed grey-box model provided more stable free simulation and more interpretable parameters than the black-box approach. Examples of identification results for the temperature and level channels are shown in Fig. 3.

## Modeling APCS communication channels

A key feature of the proposed approach is the direct inclusion of the hardware architecture in the mathematical model of the system. In conventional models, the control system is treated as ideal: measurements are transmitted instantaneously, computations have no delay, and control commands are delivered without losses. These assumptions do not hold in an actual APCS. A signal follows the sequence: sensor, input module, system bus, PLC, system bus, output module, and actuator. The main contribution to the total transmission delay comes from the PLC application cycle. This cycle is substantially shorter for the MKLogic-500 PLCs (Nefteavtomatika JSC, Ufa) used in the synthesized architecture than for the REGUL R500 PLCs.

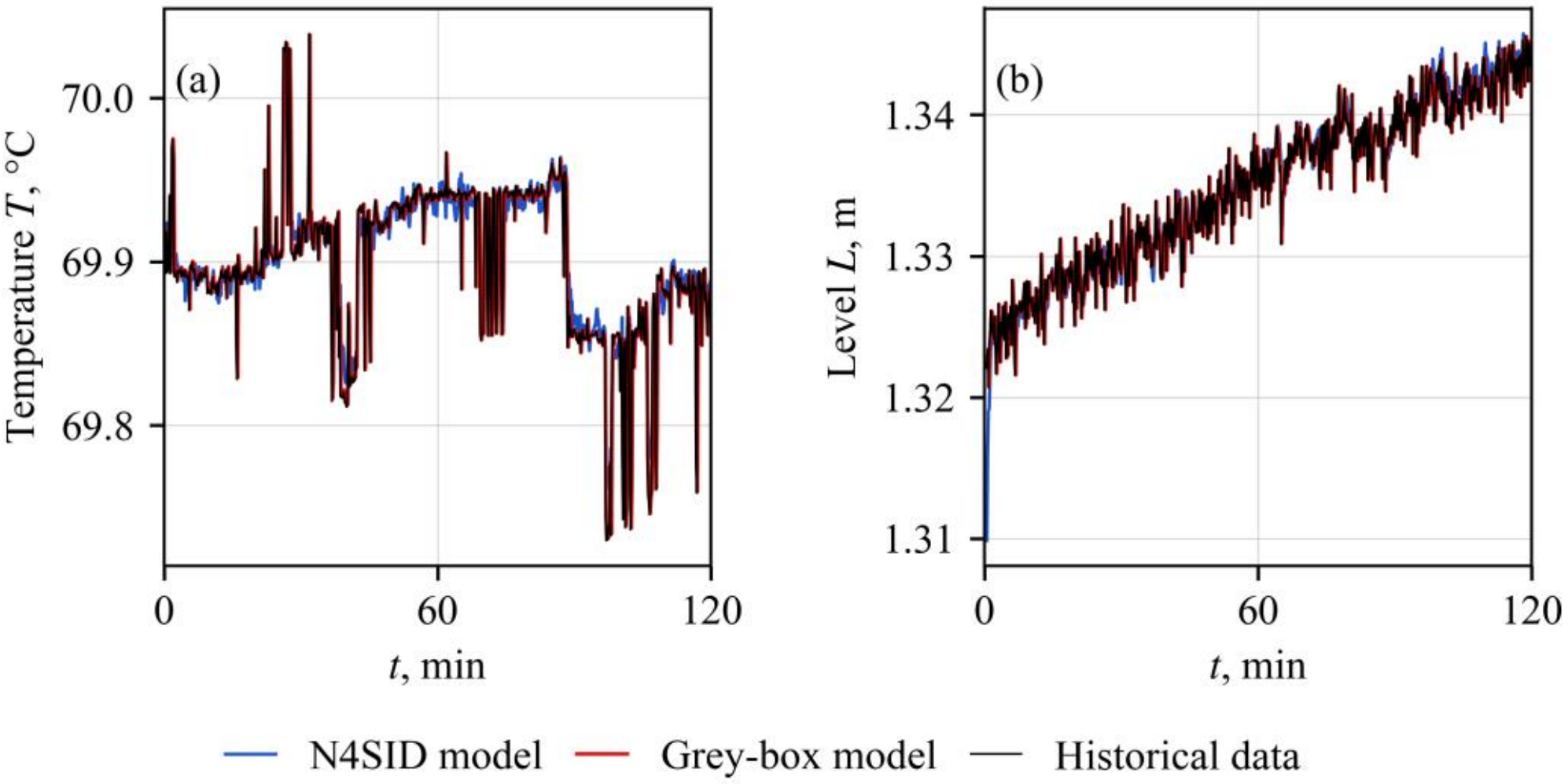

Fig. 3. Model parameter identification results: (a) absorber feed acid temperature; (b) acid level in the tank

System delays depend on input/output module conversion times, network transmission times, polling intervals, and the PLC application cycle. A generalized system model with transmission delay is:

$$\dot{x}(\mathrm{t}) = Ax(t) + Bu(t - \tau(t)) + G_m d_m(t) + G_h d_h(t), \tag{17}$$

where $\tau(t)$ is the time-varying information transmission delay. The delay is represented as the sum of a mean and a random component:

$$\tau(t) = \tau_0 + \delta\tau(t), \tag{18}$$

where $\tau_0$ is the mean delay and $\delta\tau(t)$ is the random component. A truncated normal distribution is used, with bounds calculated from equipment characteristics. Network transmission is subject to packet losses, which are modeled by a binary process with a Bernoulli distribution:

$$\theta_k \in \{0,1\}, \tag{19}$$

where $\theta_k = 1$ corresponds to successful packet transmission and $\theta_k = 0$ corresponds to information loss.

The control input in the system with packet losses is described by:

$$u_k = \theta_k u_c(k) + (1 - \theta_k) u_{k-1}, \tag{20}$$

where $u_c(k)$ is the computed control command and $u_{k-1}$ is the previous control input.

The packet loss probability is used to assess communication channel performance:

$$P_{loss} = \frac{N_{loss}}{N_{all}}, \tag{21}$$

where $N_{loss}$ is the number of lost packets and $N_{all}$ is the total number of transmitted packets.

Communication channel parameters are given in Table 2.

*Table 2*

**Communication channel parameters**

| Parameter | Value | Unit |
| --- | --- | --- |
| Analog input module conversion time (4–20 mA) | 2 | ms |
| Analog input module conversion time | 12 | ms |
| Analog output module settling time | 2 | ms |
| Digital output module switching time | 0.15 | ms |
| Concentrator bus polling cycle | 1 | ms |
| Concentrator response delay over Modbus | 50 | ms |
| Switch delay | 0.01 | ms |
| REGUL R500 PLC application cycle | 500 | ms |
| MKLogic-500 PLC application cycle | 100 | ms |

A block diagram of the networked control system, comprising the plant model, communication channel models, and controller, is shown in Fig. 4.

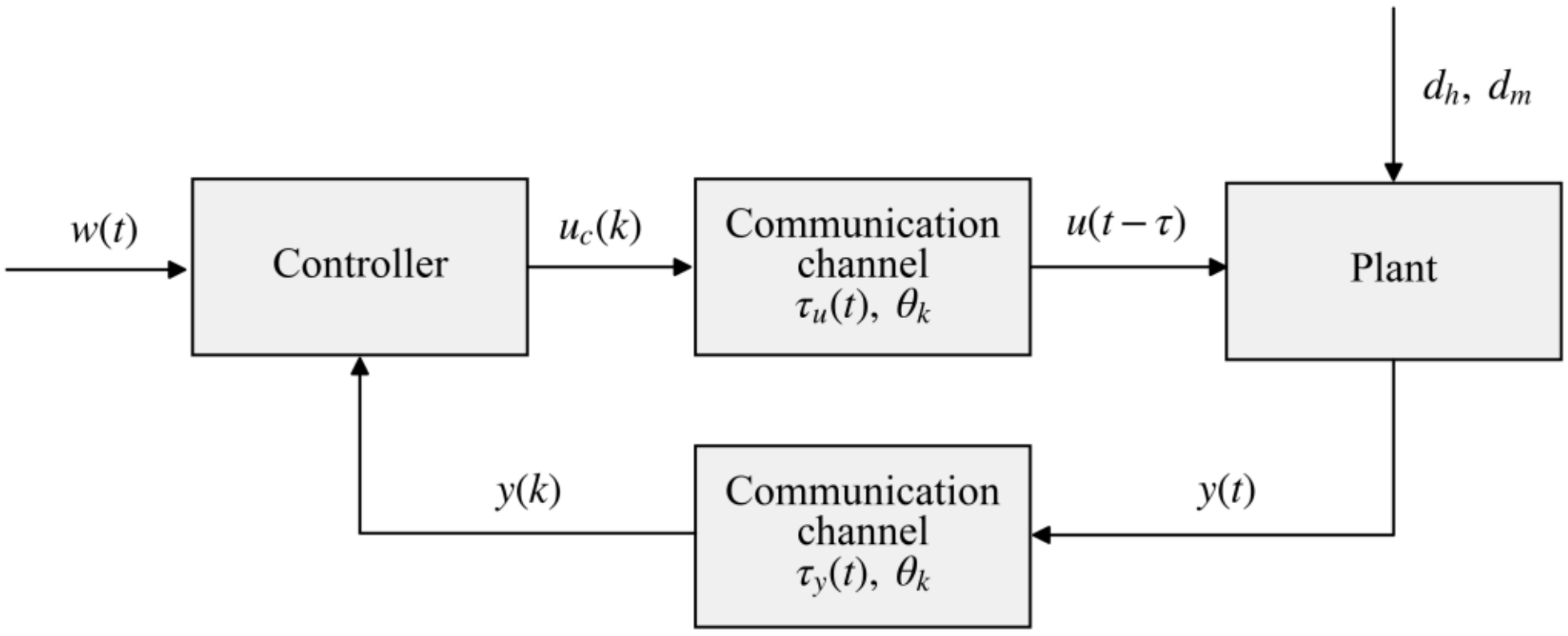

Fig. 4. Block diagram of the system with communication channels

## Controller synthesis using linear matrix inequalities

After the mathematical model was developed, a controller was synthesized for the APCS hardware architectures under study using linear matrix inequalities (LMIs). This approach allows plant dimensionality, model uncertainties, unmeasured disturbances, and control input constraints to be considered. A common controller $K$, designed for the nominal delay-free model (11), is used to compare the effects of the architectures under identical synthesis conditions. This isolates the contribution of the hardware architecture from differences in controller tuning. The controller is synthesized to guarantee stability and a specified disturbance attenuation level. Its robustness to network delays is then checked using a separate condition, while the effect of packet losses is evaluated through closed-loop simulation.

The control law is:

$$u(t) = -Kx(t), \tag{22}$$

where $K$ is the controller gain matrix. A quadratic Lyapunov function is used for stability analysis:

$$V(x) = x^T P x, \tag{23}$$

where $P = P^T > 0$ is a positive definite matrix. Substitution of $u = -Kx$ yields the closed-loop system $\dot{x} = (A - BK)x$, whose stability condition is:

$$(A - BK)^T P + P(A - BK) < 0. \tag{24}$$

This condition is bilinear in $P$ and $K$. To obtain an LMI, inequality (24) is multiplied on both sides by $Q = P^{-1}$, and the change of variables $Y = KQ$ is introduced. The stability condition then becomes linear in $Q$ and $Y$:

$$AQ + QA^T - BY - Y^T B^T < 0, \tag{25}$$

The $H_\infty$ approach is used to provide robustness to disturbances. The controlled output $z = C_z x + D_z u$ and the external disturbance $\omega$, which enters (11) through $B_w = G_h$ (the unmeasured disturbance matrix), must satisfy $\|z\|_2 < \gamma \|\omega\|_2$, where $\gamma$ is the attenuation level. In this study, $C_z = C_y$ is adopted, so the controlled output coincides with the measured output, and $D_z = 0$ is used, with no direct disturbance feedthrough to the controlled output. The existence of a controller $u = -Kx$ for a specified $\gamma$ is expressed by the following block LMI in $Q = Q^T > 0$ and $Y$:

$$\begin{bmatrix} AQ + QA^T - BY - Y^T B^T & B_w & (C_z Q - D_z Y)^T \\ B_w^T & -\gamma I & 0 \\ C_z Q - D_z Y & 0 & -\gamma I \end{bmatrix} < 0, \tag{26}$$

whose solution for $Q$ and $Y$ determines the controller gain matrix:

$$K = YQ^{-1}. \tag{27}$$

The measured variables are absorber feed concentration $C_{mix}$, temperature $T$, level $L$, and flow rate $F$. Unmeasured state variables are reconstructed by an observer whose gain matrix is obtained from the LMI dual to (26). Stability of the closed-loop system with the observer is confirmed by directly checking the eigenvalues of its matrix. Robustness of the synthesized controller to network delay is checked using the following condition. With $u(t) = -Kx(t - \tau(t))$ and $0 \leq \tau(t) \leq \tau_{max}$, the closed-loop system $\dot{x}(t) = Ax(t) - BKx(t - \tau(t))$ is asymptotically stable if matrices $P > 0$, $Q_d > 0$, and $R_d > 0$ exist such that

$$\begin{bmatrix} A^T P + PA + Q_d - R_d & -PBK + R_d & \tau_{max} A^T R_d \\ -(BK)^T P + R_d & -Q_d - R_d & -\tau_{max} (BK)^T R_d \\ \tau_{max} R_d A & -\tau_{max} R_d BK & -R_d \end{bmatrix} < 0, \tag{28}$$

The largest $\tau_{max}$ for which (28) is feasible defines the allowable network delay. Comparing $\tau_{max}$ with the actual delays of the architectures (Tables 1 and 3) provides a quantitative robustness margin. The synthesis results showed acceptable control performance. Architecture (b) has a larger margin relative to $\tau_{max}$ because its shorter

PLC cycle reduces the signal processing time. Synthesis using (26) yielded a guaranteed disturbance attenuation level of $\gamma = 3.02$, while condition (28) gave a common allowable network delay of $\tau_{max} = 0.76$ s for both architectures. The actual delays (Table 1) are 0.355 s for architecture (b) and 0.755 s for architecture (a), giving robustness margins of 0.405 s and 0.005 s, respectively. Architecture (a) is therefore close to the boundary of the feasible region.

## Simulation results and comparative analysis

Closed-loop multiple-input multiple-output (MIMO) systems were simulated for architectures (a) and (b), using the synthesized $H_\infty$ controller and models of transmission delays and packet losses. The longer cycle of the REGUL R500 PLCs in architecture (a), 500 ms compared with 100 ms for the MKLogic-500 PLCs in architecture (b), increases the signal delay and settling time and impairs control performance. This effect is most pronounced in the fast flow control loop.

Step responses of the flow and temperature channels for the two architectures are shown in Figs. 5 and 6. The resulting control performance metrics are given in Table 3. Integral errors were calculated from the normalized control error $e(t) = (y(t) - y_{set})/D$, where $D$ is the allowable deviation (control band) of the corresponding variable: $\mathrm{IAE} = \int |e(t)|dt$ and $\mathrm{ISE} = \int e(t)^2 dt$. The normalized error is dimensionless, so $\mathrm{IAE}$ and $\mathrm{ISE}$ have units of seconds. During transients, $|e(t)|$ exceeds unity, which explains $\mathrm{ISE} > \mathrm{IAE}$ in Table 3.

*Table 3*

**Control performance metrics**

| Metric | Flow $F$, architecture (a) | Flow $F$, architecture (b) | Temperature $T$, architecture (a) | Temperature $T$, architecture (b) |
|---|---|---|---|---|
| Settling time, s | 4.5 | 1.8 | 4040 | 4040 |
| Overshoot, % | 0 | 0.3 | 0 | 0 |
| Integral of absolute error (IAE) | 68 | 41 | 5130 | 5130 |
| Integral of squared error (ISE) | 2660 | 1540 | 12950 | 12940 |

For the slow temperature, level, and concentration loops, the ratio of the maximum delay to the time constant does not exceed 0.001. Consequently, the variances of the metrics $IAE, ISE$ over different realizations of $\tau(t)$ and $\theta_k$ are negligible. This is confirmed by the nearly identical values of $\mathrm{IAE}$ and $\mathrm{ISE}$ for the temperature loop in the two architectures. The fast flow loop was compared using identical random delay realizations for both architectures, generated from the same random sequence. This removes the contribution of randomness to the observed difference in performance metrics.

The simulations showed that control performance depends on the hardware architecture. The largest differences were observed in the fast flow control loop (Fig. 5). The temperature control loop (Fig. 6) was almost insensitive to delays. Its settling time was practically identical for both architectures because the delay was negligible relative to the loop time constant. In architecture (b), the shorter MKLogic-500 PLC cycle minimized delays and enabled rapid disturbance rejection. In architecture (a), the longer REGUL R500 PLC cycle increased the signal processing time and resulted in a noticeably longer settling time.

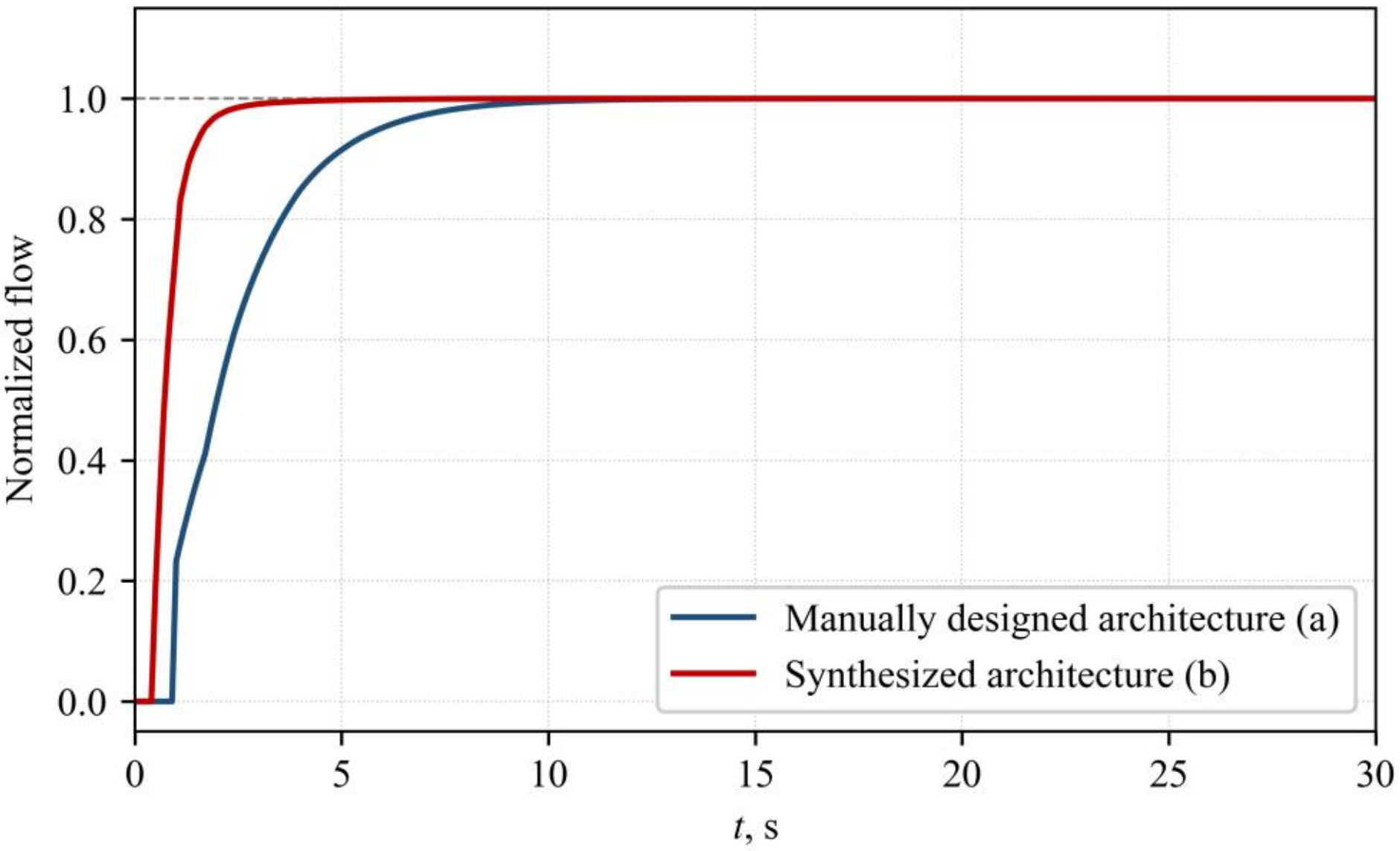

Fig. 5. Step response of the flow channel

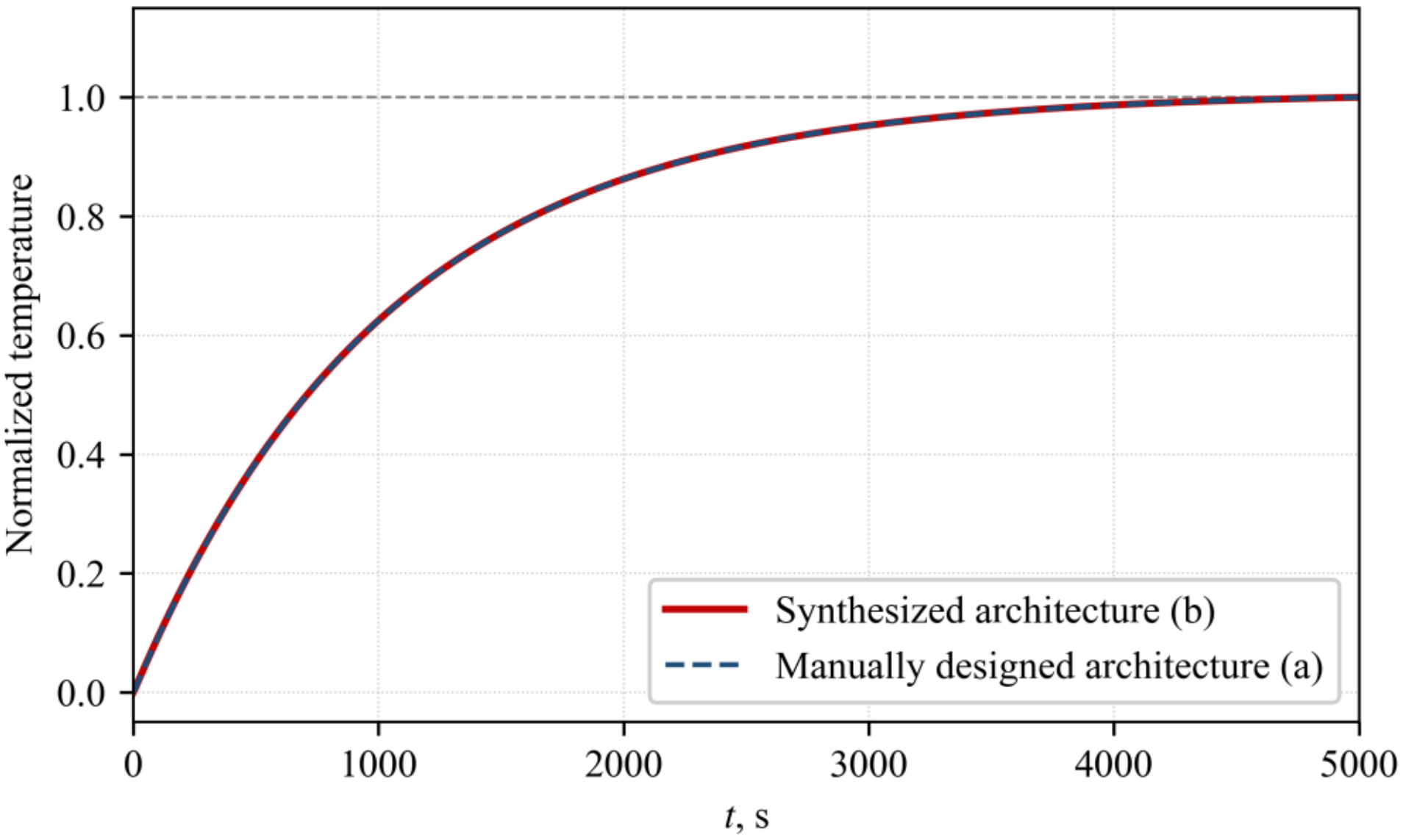

Fig. 6. Step response of the temperature channel

In addition to dynamic performance, the architectures differ in their static characteristics (Table 1). According to reliability criterion (4), architecture (a) has a lower failure probability but a higher cost. The signal processing time, refined using actual equipment characteristics, is lower for architecture (b). Despite the additional concentrator level, its MKLogic-500 PLCs have a substantially shorter application cycle than the REGUL R500 PLCs.

The results are consistent with the physical behavior of networked control systems. The sensitivity of a control loop to network delays is determined by the ratio of the delay to the loop time constant. This ratio is highest for the fast flow loop, where differences in signal processing time between the architectures are most apparent. For slow loops with large time constants, the effect of delays is negligible. This observation supports a practical conclusion: the architecture obtained by cost minimization maintains control performance and, through the use of high-performance PLCs, reduces the signal processing time. Thus, cost minimization does not impair the closed-loop dynamics in the case considered.

The results confirm the need to account for hardware architecture in APCS design. A dynamic plant model allows actual plant dynamics to be considered, alternative architectures to be compared before implementation, and control performance to be quantified for each option. Compared with an approach based solely on static criteria, the proposed method provides a quantitative basis for selecting a hardware architecture at an early design stage.

## Conclusion

A method has been proposed for verifying APCS hardware architecture selection using a dynamic model of the industrial process. Existing architecture synthesis methods evaluate architectures using static criteria of cost, reliability, and performance. The proposed approach also accounts for the effect of hardware architecture on the control performance of the dynamic process by representing the architecture as communication channels with delay and packet loss models.

A state-space model of a sulfuric acid absorption unit was developed, its parameters were identified from historical data, and a controller was synthesized. Controller robustness to network delays was verified. Closed-loop multivariable simulations were performed for two specific architectures: one designed manually and one synthesized algorithmically. The architectures were compared using the integral of absolute error (IAE) and integral of squared error (ISE), calculated from the control error normalized by the control band, together with settling time and overshoot.

The simulation results showed that the architecture synthesized by cost minimization provided control performance comparable to the manually designed architecture, with improved performance in fast control loops. This advantage resulted from the use of high-performance PLCs with a shorter application cycle. The synthesized architecture also had a somewhat higher failure probability, although it remained within the allowable limit $\mathcal{P}_{max}$. The final architecture selection therefore depends on the trade-off between cost, reliability, and performance.

Further research will address model extension, the use of machine learning methods for identification, and the application of large language models to select the most critical units requiring verification.

## REFERENCES

1. Open APCS: Concept and Technical Solutions [Electronic resource] / Mezhotraslevaya rabochaya gruppa "Otkrytaya ASUTP". Available at: https://openapc.ru/ (accessed June 19, 2026). (In Russian)
2. Rezchikov A.F., Bol’shakov A.A., Petrov D.Yu., Yakovlev D.D. Algorithm for Optimizing the Structures of Robotic Assembly Complexes // Avtomatizatsiya v promyshlennosti. 2025. No. 5. Pp. 3–10. EDN: XPPIYI. (In Russian)
3. Tyryshkin S.Yu. Technologies for Combinatorial Optimization of Process Control Systems of Modern Industries Based on Quantum Technologies and Homogeneous Computing Environments: monograph. Moscow, Akademiya Estestvoznaniya, 2025. 240 pp. DOI: 10.17513/np.647. (In Russian)
4. Zakirzyanov R.M. A Method For Optimizing The Structure Of The Software And Hardware Complex Of A Distributed Process Control System For Large Industrial Enterprises // 2025 18th International Conference on Management of Large-Scale System Development (MLSD). Moscow, 2025. Pp. 1–5. DOI: 10.1109/MLSD65526.2025.11220659.

5. Zakirzyanov R.M. Application of Metaheuristic Algorithms for Optimizing the Structure of Industrial Control System // 2025 VI International Conference on Control in Technical Systems (CTS). Saint Petersburg, 2025. Pp. 34–36. DOI: 10.1109/CTS67336.2025.11196304.
6. Zakirzyanov R.M. Criteria for Selecting the Optimal Structure of a Distributed Process Control System for Large Industrial Enterprises // Matematicheskie metody v tekhnologiyakh i tekhnike. 2024. No. 10. Pp. 17–23. EDN: WVOPZN. (In Russian)
7. Gladkov L.A., Kravchenko Yu.A., Kureychik V.V., Rodzin S.I. Intelligent Systems: Models and Methods of Metaheuristic Optimization. Cheboksary, Sreda, 2024. 228 pp. EDN: KNHQTN. (In Russian)
8. GOST R 57700.37-2021. Computer Models and Simulation. Digital Twins of Products. General Provisions. Moscow, Russian Institute for Standardization, 2021. 15 pp. (In Russian)
9. Onufrey A.Yu., Razumov A.V., Kakaev V.V. Method of Structure Optimization in Hierarchical Distributed Control Systems // Nauchno-tekhnicheskiy vestnik informatsionnykh tekhnologiy, mekhaniki i optiki. 2023. Vol. 23, no. 1. Pp. 44–53. EDN: ELLKBX. (In Russian)
10. Zakirzyanov R.M. Optimization of the Structure of a Distributed Control System for a Continuous Process in the Chemical Industry // Matematicheskie metody v tekhnologiyakh i tekhnike. 2025. No. 7. Pp. 41–47. EDN: BJIBIQ. (In Russian)
11. Tsvirkun A.D. Fundamentals of Synthesis of the Structure of Complex Systems. Moscow, Nauka, 1982. 200 pp. (In Russian)
12. Novikov D.A., Gubko M.V. Methods for Optimizing the Structure of Hierarchical Systems // Upravlenie razvitiem krupnomasshtabnykh sistem. Vyp. 2. Moscow, V. A. Trapeznikov Institute of Control Sciences, Russian Academy of Sciences, 2015. Pp. 359–377. EDN: YGNUGP. (In Russian)
13. Holland J.H. Adaptation in Natural and Artificial Systems. University of Michigan Press, 1975. 183 p.
14. Kennedy J., Eberhart R. Particle swarm optimization // International Conference on Neural Networks (ICNN'95), Perth, Australia, 1995. Vol. 4. P. 1942–1948. DOI: 10.1109/ICNN.1995.488968.
15. Mirjalili S., Mirjalili S.M., Lewis A. Grey Wolf Optimizer // Advances in Engineering Software, 2014. Vol. 69. Pp. 46–61. DOI: 10.1016/j.advengsoft.2013.12.007.
16. Dorigo M., Maniezzo V., Colorni A. Ant System: Optimization by a Colony of Cooperating Agents // IEEE Transactions on Systems, Man, and Cybernetics, Part B (Cybernetics), 1996. Vol. 26, no. 1. Pp. 29–41. DOI: 10.1109/3477.484436.
17. Hespanha J.P., Naghshtabrizi P., Xu Y. A Survey of Recent Results in Networked Control Systems // Proceedings of the IEEE, 2007. Vol. 95, no. 1. Pp. 138–162. DOI: 10.1109/JPROC.2006.887288.
18. Polyak B.T., Khlebnikov M.V., Shcherbakov P.S. Control of Linear Systems Subject to Exogenous Disturbances: The Linear Matrix Inequality Approach. Moscow, LENAND, 2014. 560 pp. (In Russian)
19. Boyd S., El Ghaoui L., Feron E., Balakrishnan V. Linear Matrix Inequalities in System and Control Theory. SIAM, 1994. 205 p.
20. Kafarov V.V., Glebov M.B. Mathematical Modeling of the Main Processes of Chemical Production: A Textbook. 2nd ed. (reprint of the 1991 ed.). Moscow, Yurayt, 2026. 403 pp. (In Russian)
21. Kiss A.A., Bildea C.S., Grievink J. Dynamic modeling and process optimization of an industrial sulfuric acid plant // Chemical Engineering Journal, 2010. Vol. 158, Iss. 2. Pp. 241–249. DOI: 10.1016/j.cej.2010.01.023.
22. Vasil’ev B.T., Otvagina M.I. Sulfuric Acid Technology. Moscow, Khimiya, 1985. 384 pp. (In Russian)
23. Zakirzyanov R.M., Latypov A.R., Shpilev A.I. Experience of Import Substitution of Automated Process Control Systems for Continuous Production in the Chemical Industry // Avtomatizatsiya v promyshlennosti. 2025. No. 12. Pp. 43–48. EDN: MWSHQV. (In Russian)
24. Van Overschee P., De Moor B. N4SID: Subspace algorithms for the identification of combined deterministic-stochastic systems // Automatica, 1994. Vol. 30, no. 1. Pp. 75–93. DOI: 10.1016/0005-1098(94)90230-5.